\documentclass{article}
\pdfoutput=1 
\usepackage{titling}

\usepackage{etoolbox} 
\usepackage{graphicx}
\usepackage[T1]{fontenc}
\usepackage{amsmath,amssymb,mathtools,slashed}
\usepackage{color,xcolor}
\definecolor{blue}{rgb}{0,0,0.5}
\usepackage[utf8]{inputenc}
\usepackage{enumerate}
\usepackage[printonlyused]{acronym}
\usepackage{footnote}
\makesavenoteenv{tabular} 
\makesavenoteenv{table} 
\usepackage{booktabs}
\usepackage{slashed}
\usepackage{hhline}
\usepackage{multirow}
\usepackage{cancel}
\usepackage[normalem]{ulem}
\usepackage{appendix}
\usepackage{subcaption}
\usepackage[numbers,sort&compress]{natbib}
\usepackage[hidelinks]{hyperref}
\usepackage{caption}
\usepackage{authblk}
\usepackage{abstract}

\usepackage{graphicx}
\title{\textbf{Intermediate $\pi^0,\eta, \eta'$-mesons in $D^+ \to \pi^+ \ell^+ \ell^-$ decays}}
\author[1,2]{Anshika Bansal\thanks{ anshika.bansal@matfyz.cuni.cz}}
\author[1]{Alexander Khodjamirian\thanks{khodjamirian@physik.uni-siegen.de}}
\author[1]{Thomas Mannel\thanks{mannel@physik.uni-siegen.de}}
\affil[1]{Theoretische Physik 1, Center for Particle Physics Siegen (CPPS), 
\linebreak Cluster of Excellence “Color meets Flavor” 
\linebreak Universit\"at Siegen, D-57068 Siegen, Germany}
\affil[2]{Institute of Particle and Nuclear Physics, Charles University, \linebreak  V Hole\v{s}ovi\v{c}k\'ach 2, 180 00 Prague, Czech Republic}

\date{}

\begin{document}

\maketitle
\flushbottom
\begin{abstract}
\noindent
{{\bf Abstract:} \\
In this paper, we update our Standard Model predictions
\cite{Bansal:2025hcf}
for the $D^+ \to \pi^+ \ell^+\ell^-$ decay, obtaining and including the contributions from the intermediate pseudoscalar ($\pi^0$, $\eta$ and $\eta'$) mesons for both electron and muon final states. We use the recently improved predictions for the leptonic widths of $\pi^0$, $\eta$, $\eta'$, which take into account
the strong dependence on the mass of final-state leptons.
As a result of this addition, the differential observables of $D^+ \to \pi^+ \ell^+\ell^-$  changes inessentially and  only in those bins  of the lepton-pair invariant mass which include the pseudoscalar mesons.
}
\end{abstract}

\section{Introduction}
In the context of searching for possible new-physics effects in flavour-changing  
$c\to u$ transitions, the decay $D^+ \to \pi^+ \ell^+ \ell^-$ and similar FCNC processes play
an important role, a discussion of the theoretical background can be found  e.g. in 
\cite{Gisbert:2024kob}. From the experimental side, the muon mode of these type of  decays is
currently being searched for at LHCb \cite{LHCb:2020car}, whereas the electron mode is 
accessible at Belle II. A search for a related decay channel 
 $D_s^+ \to \pi^+ e^+ e^-$ was also accomplished by BESIII \cite{BESIII:2024nrw}.

In Standard Model (SM), the dominant  $O(\alpha_{em})$ mechanism of 
$D^+ \to \pi^+ \ell^+ \ell^-$ is a combination of a weak single-Cabibbo-suppressed transition with a virtual-photon exchange between quarks and lepton pair. This part of the decay amplitude is reduced to the nonlocal $D\to \pi\gamma^*$ form factor. Recently, in \cite{Bansal:2025hcf}, we obtained this  form factor, calculating it from QCD light-cone sum rule (LCSR) at spacelike photon virtualities and matching  it to the hadronic dispersion relation. In the timelike region, the $D\to \pi\gamma^*$ form factor is dominated 
by resonance terms of the intermediate vector mesons. Estimates of 
$D^+ \to \pi^+ \ell^+ \ell^-$ decay amplitude 
based on QCD factorization can also be found  in \cite{Bharucha:2020eup}, based on the method used in {\cite{Feldmann:2017izn}}. Moreover, the prospects  of lattice QCD to evaluate this type of nonlocal amplitudes were recently discussed in \cite{Juttner:2026fui}.

If the invariant mass of the lepton pair approaches the mass of a $\pi^0,\eta$ or $\eta'$, each
intermediate pseudoscalar meson generates a narrow resonance contribution
to the $D^+ \to \pi^+ \ell^+ \ell^-$ amplitude. However, looking at the relevant Feynman diagrams, we see  that these contributions are of  $O(\alpha_{em}^2)$. Hence, while the impact of $\pi^0,\eta$ and $\eta'$ mesons on the total rate can be neglected, since they are suppressed at least by an additional factor of $\alpha_{em} / \pi$, these intermediate states will play a role once differential or partial rates are considered.  In fact, in narrow bins centered around the masses of the $\pi^0,\eta$ or $\eta'$ states, the resonance enhancement of these states can turn their contributions into the leading ones.

In this paper, we  update 
the  differential branching fraction  of $D^+ \to \pi^+ \ell^+ \ell^-$  obtained in \cite{Bansal:2025hcf} as a function of the lepton-pair invariant 
mass, adding the 
contributions of  intermediate pseudoscalar mesons. 
To this end, the data on the weak $D\to\pi P$ (with $P=\pi^0, \eta, \eta'$) decays are combined with the available knowledge on the $P \to \ell^+\ell^-$ amplitudes. In particular, we use a recent comprehensive analysis \cite{Messerli:2025rnv,Hoferichter:2021lct} of $\pi^0,\eta^{(')}\to \ell^+\ell^-$ amplitudes. In the following, we 
describe the contributions of intermediate pseudoscalar mesons to the 
$D^+ \to \pi^+ \ell^+ \ell^-$ amplitude and present the updated predictions for the differential branching fractions  for both muon and electron modes of this decay.

\section{The \texorpdfstring{$D^+ \to \pi^+ \ell^+ \ell^-$}{D+ -> pi+ l+ l-} amplitude}
\begin{figure}[ht]
    \centering
    \begin{subfigure}{0.49\textwidth}
    \centering
    \includegraphics[width=0.9\linewidth]{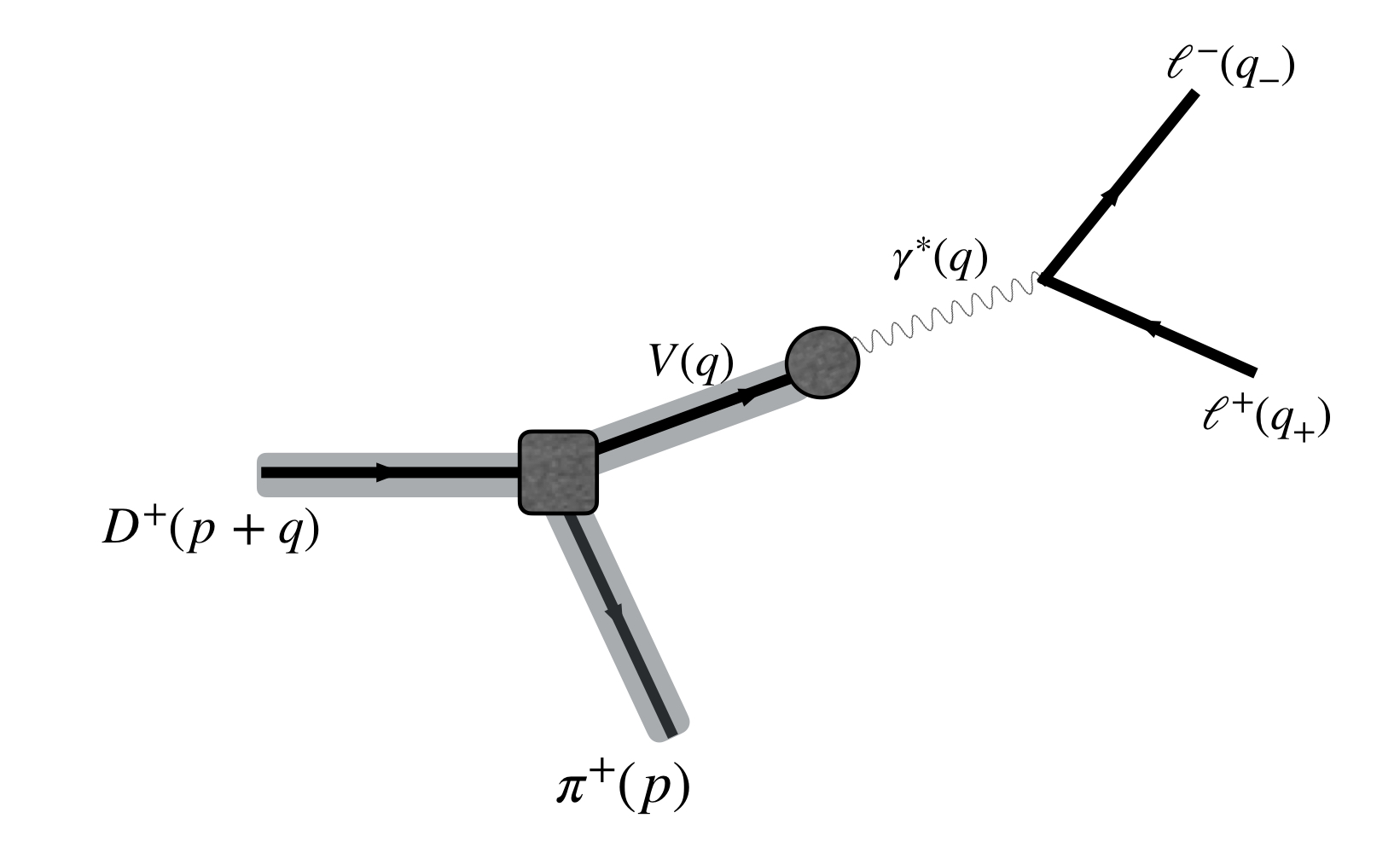}
    \caption{}
    \end{subfigure}
 \begin{subfigure}{0.49\textwidth}
 \centering
    \includegraphics[width=0.9\linewidth]{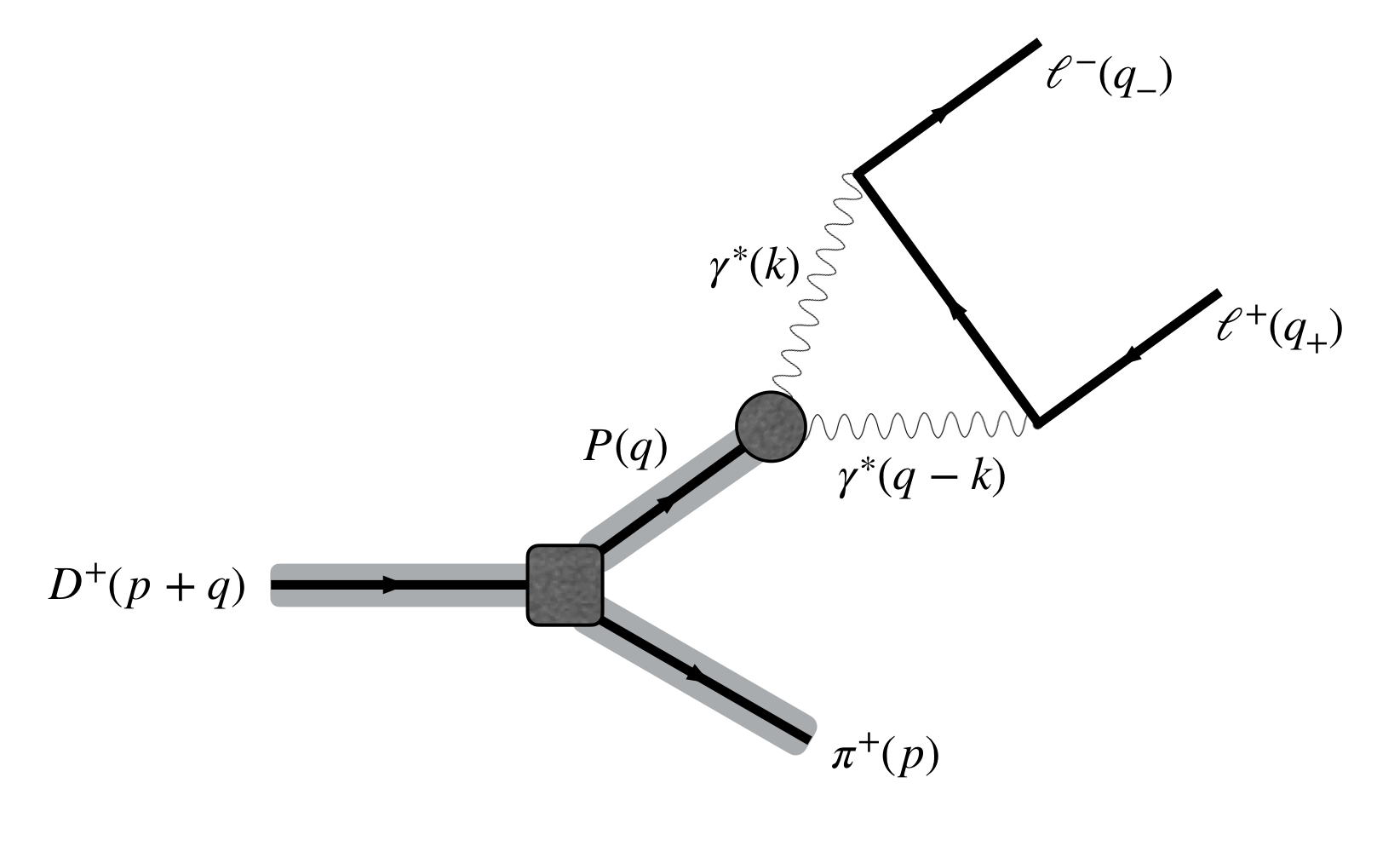}
    \caption{}
    \end{subfigure}
    \caption{The graphical representation of long-distance contributions to $ D^+ \to \pi^+ \ell^+ \ell^-$ decay; $V(P)$ denote the intermediate vector 
    (pseudoscalar) mesons.}
    \label{fig:Pll}
\end{figure}

Retaining in the weak effective Hamiltonian only the
dominant current-current operators, we describe 
the process $D^+ \to \pi^+ \ell^+ \ell^-$ by the following amplitude:
\begin{eqnarray}
&&A(D^+\to \pi^+\ell^+\ell^-) = -\left(\frac{16\pi\alpha_{em}G_F}{\sqrt{2}}\right)
\lambda_{d} \bar{u}_\ell(q_-)\gamma^\mu v_\ell(q_+)p_\mu
{\cal A}_{(D^+\to \pi^+\gamma^*)}
\nonumber \\ 
&&+ \sum_{P=\pi^0,\,\eta,\,\eta'}
\frac{A(D^+ \to \pi^+ P) A(P\to \ell^+ \ell^-)}{m_{P}^2 -q^2 -i m_{P }\Gamma_{P} } + \mbox{other contributions of} ~O(\alpha_{em}^2G_F)\,.
\label{eq:ampl} 
\end{eqnarray}
In Fig.~\ref{fig:Pll}, the diagrams corresponding to the first and second terms in  Eq.~(\ref{eq:ampl}) are shown. The first term is the leading contribution 
of $O(\alpha_{em} G_F)$, involving the weak SCS transition (with the CKM factor $\lambda_d=V_{cd}V_{ud}^*$) and 
a  virtual photon exchange. For this term we use 
the same definition of the nonlocal form factor ${\cal A}_{(D^+\to \pi^+\gamma^*)}$
as in  \cite{Bansal:2025hcf}.
We denote by $p(q)$ the momentum of the final pion (lepton pair). Furthermore,
$q_{-(+)}$ is the momentum of the lepton (antilepton), so that $q_-+q_+=q$. 

 The second term in Eq.~(\ref{eq:ampl}) is beyond
 the approximation adopted in \cite{Bansal:2025hcf}
 and represents the resonance contributions of the intermediate pseudoscalar mesons $P=\pi^0,\, \eta,\,\eta'$. Due to parity conservation, at least two virtual photon exchanges are necessary if a pseudoscalar meson, 
 emerging in the weak $D\to \pi P$ transition,  annihilates into a lepton pair. Hence, the second term in Eq.~(\ref{eq:ampl}) is of $O(\alpha_{em}^2 G_F)$, but there are many other contributions 
 of the same order. A full account of the latter involves various diagrams
 with two virtual photons, resonant contributions of heavier pseudoscalar states with $\pi^0,\eta$ quantum numbers  as well as non-resonant states such as $\pi^+\pi^-\pi^0$, etc. To disentangle and 
 even parameterize all these contributions is a task far beyond our scope. We neglect them, since - as we will see - even the resonant contributions of  
 $\pi^0, \eta$ and $\eta'$ are only noticeable in the
 closest vicinity of their masses in the distribution of  the $D\to \pi\ell^+\ell^-$ width over the lepton-pair invariant mass. 
  
 In Eq.~(\ref{eq:ampl}), $A(D^+ \to \pi^+ P)$ and $A(P\to \ell^+ \ell^-)$ denote physical amplitudes of the $D^+ \to \pi^+ P$ and $P \to \ell^+ \ell^-$ decays, respectively. Both these amplitudes are complicated objects, in particular, the former one involves various quark topologies typical for nonleptonic decays of $D$-meson, see e.g., \cite{Cheng:2024hdo}, and, for a recent dedicated analysis, \cite{Bolognani:2024zno}. Nevertheless, the fact that a single invariant amplitude describes $D^+ \to \pi^+ P$, allows
us to extract the moduli of these weak decay amplitudes directly 
from the well measured branching fractions:
\begin{equation}
   | A(D^+ \to \pi^+ P)|= \sqrt{\frac{16 \pi m_D^3 \,\mathrm{BR}(D^+\to \pi^+ P)}{\tau_D \, \lambda\left(m_D^2,m_\pi^2,m_{P}^2\right)^{1/2}}}\,,~~(P=\pi^0,\eta,\eta')\,,
   \label{Eq:AmpDpiP}
\end{equation}
where $\lambda(x,y,z) = x^2+y^2+z^2-2xy-2xz-2yz$ is the K\"allen function.

In SM, the leptonic  decay amplitudes $A(P\to \ell^+ \ell^-)$ proceed via a triangle diagram as shown in Fig.~\ref{fig:Pll}(b). The available data \cite{ParticleDataGroup:2026mpi} on branching fractions  of the $P\to \ell^+\ell^-$ decays are limited to the modes $\pi^0\to e^+e^-$ and $\eta\to \mu^+\mu^-$. For the other three leptonic modes of $\eta,\eta'$, only upper bounds are available (see Table \ref{tab:Atilde}). Therefore, we will use theoretical results for the $P\to \ell^+ \ell^-$ amplitudes. An established method to describe them is the dispersive approach. We will use  the recent results \cite{Hoferichter:2021lct, Messerli:2025rnv}, where, applying this approach, predictions for the branching fractions  have been obtained. The  $P\to \ell^+\ell^-$ amplitude described by the  triangle loop diagram can be written as:
\begin{align}
    A(P \to \ell^+\ell^-) 
    =  \bar u(q_-,s_-)  i\gamma_5 v(q_+,s_+)
    {\cal A}_{(P\to \ell^+\ell^-)}\,,
    \label{Eq:AmpPllnew}
\end{align}
where the invariant amplitude 
${\cal A}_{(P\to \ell^+\ell^-)}$ is of order $\alpha^2_{em}$ and is proportional to $m_\ell$ reflecting the helicity suppression.   
Moreover, the computation of the triangle loop brings additional logarithmical $m_\ell$ dependence, see e.g.,\cite{Messerli:2025rnv}, where also further details are described. We obtain the magnitude of the invariant amplitide defined in (\ref{Eq:AmpPllnew}) from the 
predicted \cite{Hoferichter:2021lct, Messerli:2025rnv} branching fractions: 
\begin{equation}
     |{\cal A}_{(P\to \ell^+\ell^-)}| = \sqrt{\frac{8 \pi \,\Gamma_{\rm{tot}}^{P} \,\rm{BR}(P\to \ell^+ \ell^-)}{m_P\left(1-\frac{4 m_\ell^2}{m_{P}^2}\right)^{1/2}}}
     \label{Eq:Atilde}.
\end{equation} 

The results for all leptonic decay modes are given 
in Table~\ref{tab:Atilde} and compared with available experimental values. 
\begin{table}[ht]
    \centering
    \begin{tabular}{|c||c|c|c|c|}
    \hline
    &&&&\\[-3mm]
       Mode  & BR (Th.) & $|
       {\cal A}_{(P\to \ell^+\ell^-)}|$(Th.)
        & BR (Exp.)  & 
        $|{\cal A}_{(P\to \ell^+\ell^-)}| $ (Exp.)\\
       \hline\hline
         &&&&\\[-3mm]
       $\pi^0 \to e^+ e^-$ & $6.25\times10^{-8}$ \cite{Hoferichter:2021lct}& $ 0.30\pm 0.00   $ & $6.46\times 10^{-8}$ \cite{ParticleDataGroup:2026mpi} & $0.31\pm 0.01$\\
         \hline
         \hline
           &&&&\\[-3mm]
        $\eta \to e^+ e^-$ & $5.37(4)\times10^{-9}$ \cite{Messerli:2025rnv}& $0.57 \pm 0.01 $ & $<7 \times 10^{-7}$\cite{ParticleDataGroup:2026mpi}  & $<6.49$\\
         \hline
           &&&&\\[-3mm]
        $\eta \to \mu^+ \mu^-$  & $4.54(4)\times10^{-6}$ \cite{Messerli:2025rnv}& $17.20 \pm 0.34 $ & $(5.02\pm 0.35)\times10^{-6}$ \cite{LHCb:2026srw} & $18.08 \pm 0.72$ \\
         \hline\hline
           &&&&\\[-3mm]
        $\eta' \to e^+ e^-$  & $1.80(3)\times10^{-10}$ \cite{Messerli:2025rnv}& $ 0.94 \pm 0.02$ & $<5.8 \times 10^{-9}$ \cite{ParticleDataGroup:2026mpi} & $<5.26$\\
         \hline
           &&&&\\[-3mm]
        $\eta' \to \mu^+ \mu^-$  & $1.22(3)\times10^{-7}$ \cite{Messerli:2025rnv}& $ 24.84 \pm 0.50$ & $<1.9 \times 10^{-7}$ \cite{LHCb:2026srw}& $<31.00$\\
         \hline
    \end{tabular}
    \caption{Numerical values for $
    |{\cal A}_{(P\to \ell^+\ell^-)}|$ in the units of $10^{-6}$.}
    \label{tab:Atilde}
\end{table}

\section{ Differential branching fraction}
With all inputs in Eq.(\ref{eq:ampl}) at hand, we calculate the differential
branching fractions of both $D^+\to \pi^+\mu^+\mu^- $ and $D^+\to \pi^- e^+ e^- $ decays. 
Since the leptonic currents in the first and second terms in the amplitude (\ref{eq:ampl}) are, respectively, vector and pseudoscalar, the interference between these two terms vanishes. Furthermore, the resonances in the amplitude, generated by the intermediate pseudoscalar mesons $ \pi^0$,\, $\eta$, and $\eta'$ are very narrow, therefore we do not expect significant interference between them as well. Moreover, in this narrow-width approximation
the contributions from pseudoscalar mesons are approaching delta functions:
\begin{equation}
     \lim_{\Gamma_P \to 0} \frac{m_P \Gamma_P}{(q^2-m_P^2)^2+m_P^2\Gamma_P^2} = \pi\delta(q^2-m_P^2).
\end{equation}
Note that in our numerical analysis below we still keep the finite widths of these mesons.

\begin{figure}[ht]
    \centering    \includegraphics[width=0.6\linewidth]{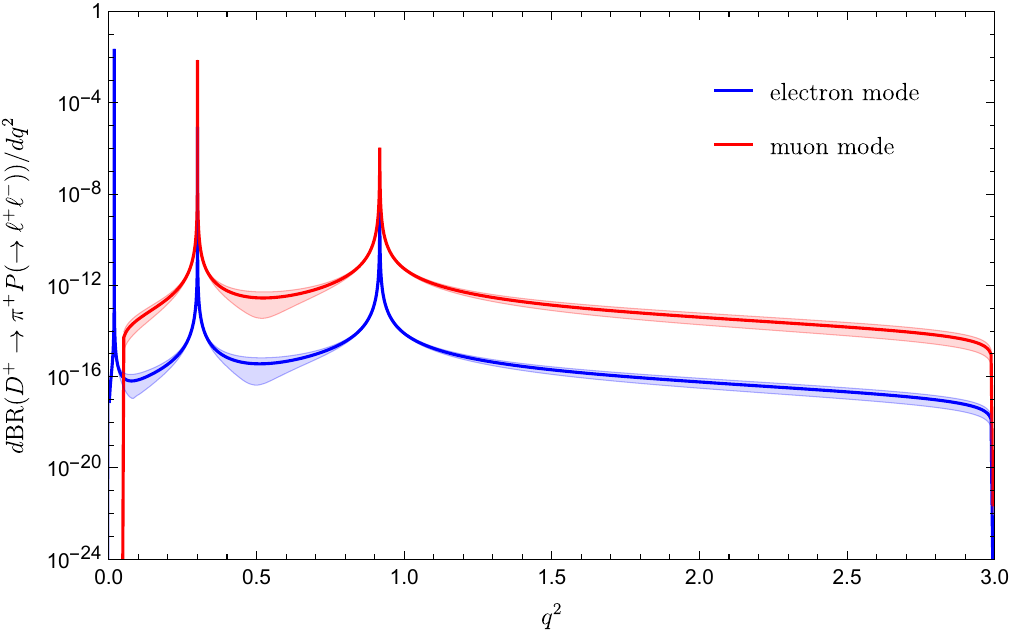}
    \caption{
    Differential branching fraction of $D^+\to\pi^+\ell^+ \ell^-$ for $\ell=e$ (blue-solid) and $\ell = \mu$ (red-solid), (in units GeV$^{-2}$) where
    only the pseudoscalar-meson contributions are retained. The shaded region represents $68\%$ interval of the Monte Carlo sample as explained in the text.}  
    \label{fig:DpiPll}
\end{figure}

In Fig.~\ref{fig:DpiPll}, we plot only the contribution of the pseudoscalar intermediate
states to the $D^+\to \pi^+ \mu^+\mu^-$ and $D^+\to \pi^+ e^+e^-$ differential branching fractions,  showing explicitly the effect of the final-state lepton mass. The relative phases of the $ \pi^0,\, \eta,\,\eta'$ contributions are sampled uniformly in the full interval $[0,2 \pi]$. Furthermore, the amplitudes in Eqs.~(\ref{Eq:AmpDpiP}) and (\ref{Eq:Atilde}) are sampled assuming Gaussian distribution  of their uncertainties. The central values in Fig.~\ref{fig:DpiPll} are the means of a Monte Carlo sample of $N=10^4$ points, and the bands represent the central $68\%$ intervals for 
both the electron and muon final states. As expected, the contributions outside the peaks of the pseudoscalar resonances are tiny. Also the interference effects between the $ \pi^0,\, \eta,\,\eta'$ resonances are negligibly small. 
\begin{figure}[ht]
    \centering
 \begin{subfigure}{0.49\textwidth}
 \centering
\includegraphics[width=0.95\linewidth]{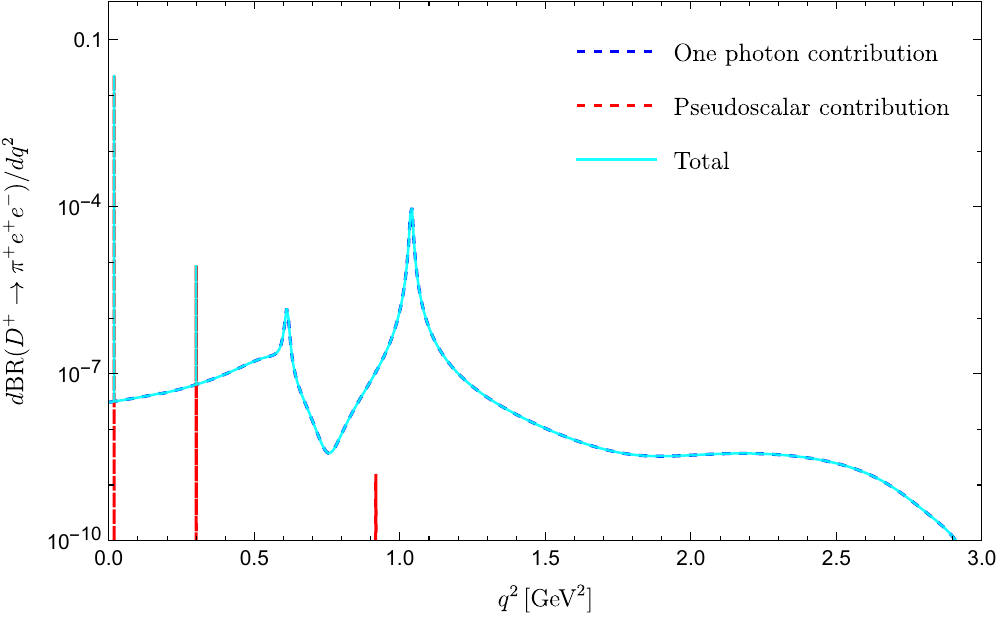}
    \caption{$D^+\to\pi^+e^+e^-$}
\end{subfigure}
\begin{subfigure}{0.49\textwidth}
 \centering
\includegraphics[width=0.95\linewidth]{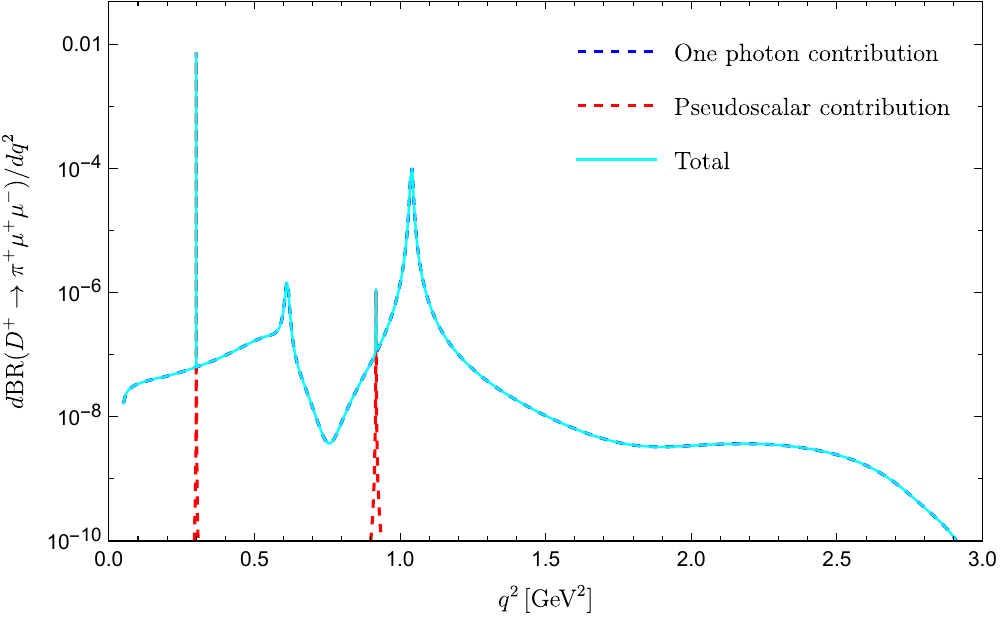}
    \caption{$D^+\to\pi^+\mu^+\mu^-$}
\end{subfigure}
    \caption{Differential branching fraction for $D^+\to\pi^+\ell^+\ell^-$ decays. The contribution of one-photon exchange dominated by vector mesons (of intermediate pseudoscalar mesons) are shown with dotted-blue (dashed-red) lines and
    their sum with a cyan-solid line. }
    \label{fig:Dpill}
\end{figure}

In Fig.~\ref{fig:Dpill}, we plot the results for the full differential branching fraction of $D^+\to \pi^+ \ell^+\ell^-$, including both parts of the amplitude shown in Fig.~\ref{fig:Pll}. For the leading $O(\alpha_{em} G_F)$ part with one-photon exchange, we use the results 
from our previous work \cite{Bansal:2025hcf}, applying a LCSR assisted dispersion relation in the $q^2$ channel (the version of  extended resonance model). As can be seen from these plots, the results are dominated by the one-photon contribution for both the electron and muon modes, except for very narrow bins around the squared masses of each intermediate pseudoscalar meson. We do not explicitly show the uncertainties in these plots. Instead, following our previous analysis, we provide the integrated branching fractions 
integrated over selected bins and collected in Table~\ref{tab:bins}. Note that the binned branching fraction is defined as
\begin{table}[ht]
\centering
\begin{tabular}{|c|c|c|c|c|}
\hline
&&&&\\[-4mm]
Bin & $q^2_{\rm min}$ & $q^2_{\rm max}$ 
&$(q^2_{\rm max}-q^2_{\rm min})\,\Delta{\cal B}^{(disp-res)}_{D^+\to \pi^+ \mu^+\mu^-}$&$(q^2_{\rm max}-q^2_{\rm min})\,\Delta{\cal B}^{(disp-res)}_{D^+\to \pi^+ e^+e^-}$ \\[1mm]
\hline
&&&&\\[-4mm]
I& $4m_\ell^2$ & $(m_\rho-\Gamma_\rho)^2$  & $1.81^{+0.14}_{-0.17} $
($1.96^{+0.14}_{-0.18}$) & $2.03^{+0.16}_{-0.20}$
\\[1mm]
\hline
&&&&\\[-4mm]
II& 
$(m_\rho-\Gamma_\rho)^2$ & $(m_\rho-\Gamma_\rho/4)^2$  & $2.19^{+0.17}_{-0.18} $ & $2.20^{+0.17}_{-0.18}$\\[1mm]
\hline
&&&&\\[-4mm]
III& 
$(m_\rho+\Gamma_\rho/4)^2$ & $(m_\rho+\Gamma_\rho)^2$  & $0.26 ^{+0.03}_{-0.03} $& $0.26^{+0.03}_{-0.03}$  \\[1mm]
\hline
&&&&\\[-4mm]
IV& $(m_\rho+\Gamma_\rho)^2$ & $(m_\phi-\Gamma_\phi)^2 $
   & $22.27 ^{+1.08}_{-1.09}$  ($22.33^{+1.08}_{-1.09}$)& $22.29^{+1.08}_{-1.09}$ \\[1mm]
\hline 
&&&&\\[-4mm]
V &$(m_\phi+\Gamma_\phi)^2$  & $1.2~\mbox{GeV}^2$
  &  $24.27 ^{+1.12}_{-1.13} $&  $24.29^{+1.12}_{-1.13}$ \\[1mm]
\hline
&&&&\\[-4mm]
VI & $1.2~\mbox{GeV}^2$  & $(m_{D^+}-m_{\pi^+})^2$
 &$1.48 ^{+0.24}_{-0.39}$ & $1.48^{+0.24}_{-0.39}$\\[1mm]
\hline
\hline
&&&&\\[-4mm]
LHCb & $4m_\mu^2$ & $(0.525~\mbox{GeV})^2$  &$0.93 ^{+0.08}_{-0.10}$& $1.15^{+0.10}_{-0.12}$\\
regions & $(1.250~\mbox{GeV})^2 $ & $(m_{D^+}-m_{\pi^+})^2$ & 
 $0.40 ^{+0.16}_{-0.25} $& $0.40^{+0.16}_{-0.25}$  \\[1mm]
\hline
\end{tabular}
\caption{ Branching fraction of the $D^+\to\pi^+\ell^+\ell^-$ ($\ell =\mu,e$) decay, integrated over bin sizes according to (\ref{eq:bin}) (in the units $10^{-8}$). The values in parenthesis reflect the updated bin I and IV values after addition of the pseudoscalar mesons contributions. In all other bins
this effect is negligible.}
\label{tab:bins}
\end{table}
\begin{equation}
\Delta {\cal B}_{(D^+ \to \pi^+ \ell^+ \ell^-)}
(q^2_{ min},q^2_{ max})\equiv
\frac{1}{(q_{max}^2-q_{min}^2)}\int\limits_{q_{min}^2}^{q_{max}^2} d s \,\frac{d \mbox{BR} (D^+ \to \pi^+ \ell^+ \ell^-)}{d s}\, . 
\label{eq:bin}
\end{equation}
As can be seen from this Table, the effect of  intermediate pseudoscalar mesons for the muon modes is noticeable only in the bins I and IV, cf. the  values presented in parenthesis next to the values originating 
only from the one-photon amplitude. In the same  Table~\ref{tab:bins}, we also show the results for the bins of the electron mode which were not presented in our previous work. For the latter bins, we do not find any noticeable difference due to pseudoscalar meson contributions.

Furthermore, we evaluated the effect of pseudoscalar mesons on the two lepton-flavour sensitive observables defined in \cite{Bause:2019vpr}. The first one tests the lepton universality in rare charm decays, and is defined as
\begin{equation}
R_\pi^D (q^2_{ min},q^2_{ max}) = \frac{\Delta {\cal B}_{(D^+ \to \pi^+ \mu^+ \mu^-)}
(q^2_{ min},q^2_{ max})}{\Delta {\cal B}_{(D^+ \to \pi^+ e^+ e^-)}
(q^2_{ min},q^2_{ max})}\,.
\end{equation}
 Although in SM the contributions of $ \pi^0,\, \eta,\,\eta'$ strongly depend on the lepton mass, we find that this effect slightly impacts only the Bins I and IV, while all other bins remain unaffected. 

The other observable we predict here  
is the so called  "flat term" \cite{Bause:2019vpr} providing a ``null test'', which is sensitive to 
the effects of possible new physics contributions from the short-distance $c \to u$ FCNCs. This term is defined as:
\begin{align} 
F_H^\ell (q^2) &= \frac{2}{\Gamma} [a^\ell(q^2)+c^\ell(q^2)] \nonumber \\
& = \frac{ \lambda(m_D^2,m_\pi^2,q^2)^{1/2}}{ m_D^3 \Gamma}\left(1-\frac{4m_\ell^2}{q^2}\right)^{1/2} \left[\frac{\alpha_{em}^2 G_F^2 \lambda_d^2  }{ \pi } \left(\frac{m_\ell^2}{q^2}\right)|\mathcal{A}_{(D^+\to \pi^+\gamma^\ast)}|^2 \lambda(m_D^2,m_\pi^2,q^2) \right. \nonumber \\
& \left. + \frac{q^2}{128 \pi^3}\left|\sum_{P=\pi^0,\,\eta,\,\eta'} \frac{|\mathcal{A}_{(P\to \ell^+\ell^-)}||A(D^+\to \pi^+P)| \, e^{i\phi_P}}{q^2-m_P^2+ i m_P \Gamma_P} \right|^2\right]\,,
\label{eq:fh}
\end{align}

where $a^\ell(q^2)$ and $c^\ell(q^2)$ are the the angular coefficients in the doubly-differential decay rate given by
\begin{equation}
\frac{d^2 \Gamma (D^+ \to \pi^+ \ell^+ \ell^-)}{dq^2 \, d \cos \theta} = a^\ell(q^2) + b^\ell (q^2) \cos \theta + c^\ell(q^2) \cos^2 \theta \,.
\end{equation}

Here $\theta$ is the angle between $\ell^-$ momentum and the momentum of the outgoing $\pi$ . Note that the coefficient $b^\ell(q^2)$ vanishes in SM. Finally, $\Gamma$ in Eq.~\ref{eq:fh} is the integrated decay rate over a certain bin from $q_{min}^2$ to $q_{max}^2$ i.e.
\begin{equation}
    \Gamma = \int_{q_{min}^2}^{q_{max}^2}dq^2\,\frac{d\Gamma(D^+\to \pi^+ \ell^+\ell^-)}{dq^2} = 2\int_{q_{min}^2}^{q_{max}^2}dq^2 \,\left(a^\ell(q^2)+\frac{c^\ell(q^2)}{3}\right)
\end{equation}

\begin{figure}[ht]
    \centering
 \begin{subfigure}{0.49\textwidth}
 \centering
\includegraphics[width=0.95\linewidth]{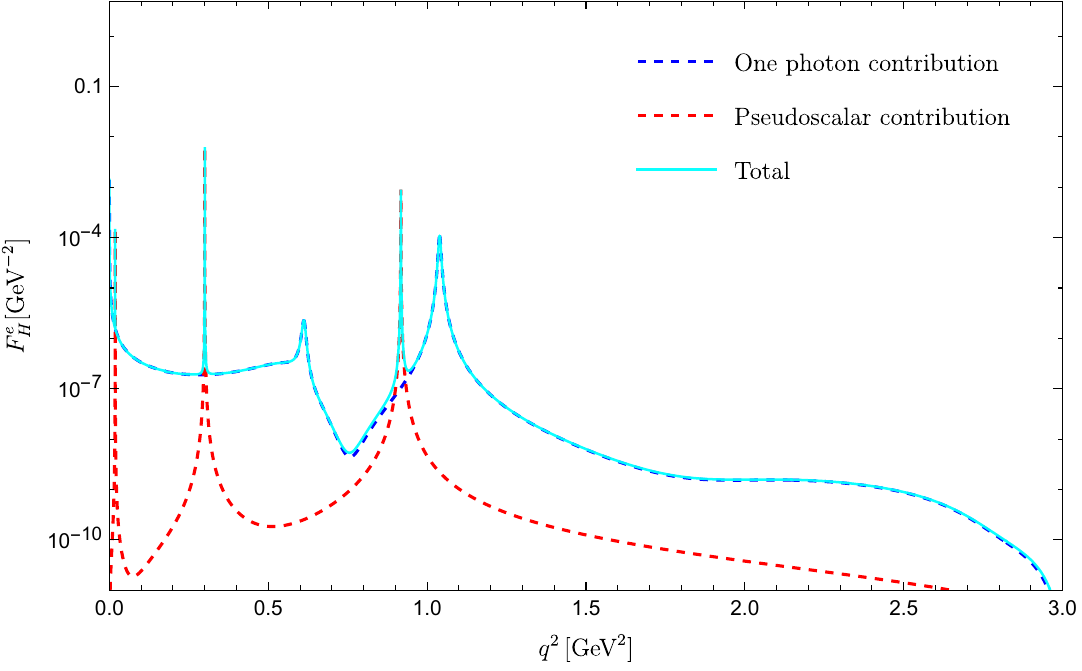}
    \caption{$D^+\to\pi^+e^+e^-$}
\end{subfigure}
\begin{subfigure}{0.49\textwidth}
 \centering
\includegraphics[width=0.95\linewidth]{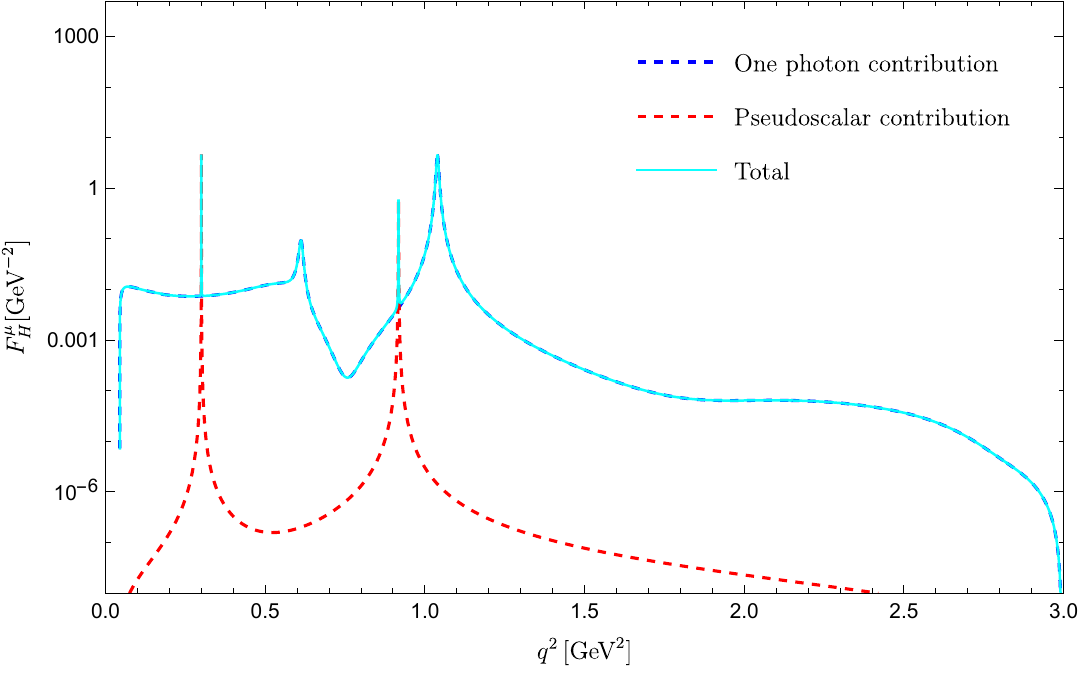}
    \caption{$D^+\to\pi^+\mu^+\mu^-$}
\end{subfigure}
    \caption{ The $q^2$-dependence of the angular observable $F_H^\ell$
    defined in (\ref{eq:fh}).}
    \label{fig:FH}
\end{figure}

 In Fig.~\ref{fig:FH}, we present our result for $F_H^\ell(q^2)$ as a function of $q^2$ using $q_{min}^2 = 4m_\ell^2$ and $q_{max}^2 =(m_D-m_\pi)^2$.
\\
It is interesting to note here that the effect of pseudoscalar resonances is more prominent for the electron mode, while the muon mode remains essentially unaffected, except again in the narrow bins around the mass squared of pseudoscalar mesons.

\section{Discussion}
In this paper, we estimate the effect of intermediate pseudoscalar mesons ($\pi^0,\, \eta,\, \eta'$) on the differential branching fraction of $D^+ \to \pi^+ \ell^+ \ell^-$. To this end, we used our result \cite{Bansal:2025hcf} for the leading one-photon contribution to the decay amplitude
obtained using LCSR assisted dispersion relation. In addition, we used improved predictions for the leptonic widths of pseudoscalar mesons \cite{Hoferichter:2021lct, Messerli:2025rnv}. Although, the contributions of intermediate pseudoscalar mesons to the $D^+ \to \pi^+ \ell^+ \ell^-$ differential rate
are expected to develop sharp peaks  located at the
$\pi^0$, $\eta$, $\eta'$ masses, their overall effect on   the currently measurable  bins remains negligibly small. In the analysis of data it will be completely sufficient  to include the contributions of neutral pseudoscalar mesons using a simple Breit-Wigner parametrization  in a narrow-width approximation, unless the size of the bins becomes very narrow.
 
Since the amplitudes involving these pseudoscalar
mesons have a strong dependence on the lepton mass, 
their contributions can play significant role in the searches for new physics using observables where the leading contribution is also proportional to the mass of lepton. With this in view, 
we also investigated the role of pseudoscalar mesons in the observables such as the lepton universality ratio and the flat term, the latter defined as a linear combination of
angular coefficients. We found that
the effect of pseudoscalar mesons depends on the size and position of the selected bins, which could  be made accessible in the future, more precise measurements.

\section*{Acknowledgements}
A.B. would like to thank Dominik Mitzel and Carolina Bolognani for the discussions which motivated this investigation. This work was funded by the Deutsche Forschungsgemeinschaft (DFG, German Research Foundation) 
by the CRC-TRR 257 “Particle Physics Phenomenology after the Higgs Discovery.” Grant No. 396021762
and supported by the Deutsche Forschungsgemeinschaft (DFG, German Research Foundation) under Germany’s Excellence Strategy – EXC 3107 – Project-ID 53376636. A.B. was partially supported by the Charles University grant PRIMUS 26/SCI/022.


\bibliographystyle{unsrturl}
\bibliography{references}

@article{ParticleDataGroup:2026mpi,
    author = "Takahashi, F. and others",
    collaboration = "Particle Data Group",
    title = "{Review of Particle Physics}",
    doi = "10.1142/s0217751x26300115",
    journal = "Int. J. Mod. Phys. A",
    volume = "41",
    number = "22",
    pages = "2630011",
    year = "2026"
}

@article{Bansal:2025hcf,
    author = "Bansal, Anshika and Khodjamirian, Alexander and Mannel, Thomas",
    title = "{$ D \to P \ell^+ \ell^-$ decays assisted by QCD light-cone sum rules}",
    eprint = "2505.21369",
    archivePrefix = "arXiv",
    primaryClass = "hep-ph",
    doi = "10.1007/JHEP08(2025)026",
    journal = "JHEP",
    volume = "08",
    pages = "026",
    year = "2025"
}

@article{Bause:2019vpr,
    author = "Bause, Rigo and Golz, Marcel and Hiller, Gudrun and Tayduganov, Andrey",
    title = "{The new physics reach of null tests with $D \rightarrow \pi \ell \ell $ and $D_s \rightarrow K \ell \ell $ decays}",
    eprint = "1909.11108",
    archivePrefix = "arXiv",
    primaryClass = "hep-ph",
    reportNumber = "DO-TH 19/11, QFET 2019-11",
    doi = "10.1140/epjc/s10052-020-7621-7",
    journal = "Eur. Phys. J. C",
    volume = "80",
    number = "1",
    pages = "65",
    year = "2020",
    note = "[Erratum: Eur.Phys.J.C 81, 219 (2021)]"
}

@article{Gisbert:2024kob,
    author = "Gisbert, Hector and Hiller, Gudrun and Suelmann, Dominik",
    title = "{Effective field theory analysis of rare 
    $|\Delta c| = |\Delta u| = 1$ charm decays}",
    eprint = "2410.00115",
    archivePrefix = "arXiv",
    primaryClass = "hep-ph",
    doi = "10.1007/JHEP12(2024)102",
    journal = "JHEP",
    volume = "12",
    pages = "102",
    year = "2024"
}

@article{LHCb:2020car,
    author = "Aaij, Roel and others",
    collaboration = "LHCb",
    title = "{Searches for 25 rare and forbidden decays of $D^{+}$ and $ {D}_s^{+} $ mesons}",
    eprint = "2011.00217",
    archivePrefix = "arXiv",
    primaryClass = "hep-ex",
    reportNumber = "LHCb-PAPER-2020-007, CERN-EP-2020-140",
    doi = "10.1007/JHEP06(2021)044",
    journal = "JHEP",
    volume = "06",
    pages = "044",
    year = "2021"
}

@article{BESIII:2024nrw,
    author = "Ablikim, Medina and others",
    collaboration = "BESIII",
    title = "{Search for rare decays of $D_s^+$ to Final States $\pi^+ e^+ e-$, $\rho^+ e^+ e^-$, 
    $ \pi^+ \pi^0 e^+ e^-$, $K^+ \pi^0 e^+e^-$, and 
    $K_S^0 \,\pi^+ e^+e^-$}",
    eprint = "2404.05973",
    archivePrefix = "arXiv",
    primaryClass = "hep-ex",
    doi = "10.1103/PhysRevLett.133.121801",
    journal = "Phys. Rev. Lett.",
    volume = "133",
    number = "12",
    pages = "121801",
    year = "2024"
}

@article{Bharucha:2020eup,
    author = "Bharucha, Aoife and Boito, Diogo and M{\'e}aux, C{\'e}dric",
    title = "{Disentangling QCD and new physics in  $D^+\to\pi^+\ell^+\ell^-$}",
    eprint = "2011.12856",
    archivePrefix = "arXiv",
    primaryClass = "hep-ph",
    reportNumber = "INT-PUB-20-048",
    doi = "10.1007/JHEP04(2021)158",
    journal = "JHEP",
    volume = "04",
    pages = "158",
    year = "2021"
}

@article{Feldmann:2017izn,
    author = {Feldmann, Thorsten and M{\"u}ller, Bastian and Seidel, Dirk},
    title = "{$D \to \rho \,\ell^+\ell^-$ decays in the QCD factorization approach}",
    eprint = "1705.05891",
    archivePrefix = "arXiv",
    primaryClass = "hep-ph",
    reportNumber = "SI-HEP-2017-09, SI-HEP-2017-09.-QFET-2015-28",
    doi = "10.1007/JHEP08(2017)105",
    journal = "JHEP",
    volume = "08",
    pages = "105",
    year = "2017"
}

@article{Juttner:2026fui,
    author = {J{\"u}ttner, Andreas},
    title = "{Standard Model tests with smeared experiment and theory}",
    eprint = "2603.15487",
    archivePrefix = "arXiv",
    primaryClass = "hep-lat",
    reportNumber = "CERN-TH-2026-050"
}

@article{LHCb:2026srw,
    author = "Aaij, Roel and others",
    collaboration = "LHCb",
    title = "{Branching fraction measurements of $\eta$ and $\eta^\prime(958)$ anomalous decays}",
    eprint = "2609.02973",
    archivePrefix = "arXiv",
    primaryClass = "hep-ex",
    reportNumber = "CERN-EP-2026-238, LHCb-PAPER-2025-047"
}

@article{Messerli:2025rnv,
    author = "Messerli, Noah and Hoferichter, Martin and Hoid, Bai-Long and Holz, Simon and Kubis, Bastian",
    title = "{Improved Standard-Model predictions for $\eta^{(')} \to \ell^{+} \ell^{-}$ }",
    eprint = "2512.13776",
    archivePrefix = "arXiv",
    primaryClass = "hep-ph",
    doi = "10.1007/JHEP04(2026)088",
    journal = "JHEP",
    volume = "04",
    pages = "088",
    year = "2026"
}

@article{Hoferichter:2021lct,
    author = {Hoferichter, Martin and Hoid, Bai-Long and Kubis, Bastian and L{\"u}dtke, Jan},
    title = "{Improved Standard-Model prediction for $\pi^0\to e^+e^-$}",
    eprint = "2105.04563",
    archivePrefix = "arXiv",
    primaryClass = "hep-ph",
    reportNumber = "UWThPh 2021-4",
    doi = "10.1103/PhysRevLett.128.172004",
    journal = "Phys. Rev. Lett.",
    volume = "128",
    number = "17",
    pages = "172004",
    year = "2022"
}

@article{Bolognani:2024zno,
    author = "Bolognani, Carolina and Nierste, Ulrich and Schacht, Stefan and Vos, K. Keri",
    title = "{Anatomy of non-leptonic two-body decays of charmed mesons into final states with {\ensuremath{\eta}}'}",
    eprint = "2410.08138",
    archivePrefix = "arXiv",
    primaryClass = "hep-ph",
    reportNumber = "Nikhef 2024-017, TTP24-040",
    doi = "10.1007/JHEP05(2025)148",
    journal = "JHEP",
    volume = "05",
    pages = "148",
    year = "2025"
}

@article{Cheng:2024hdo,
    author = "Cheng, Hai-Yang and Chiang, Cheng-Wei",
    title = "{Updated analysis of $D \to PP,\, VP,\,$ and $VV$ decays: Implications for $K_S^0-K_L^0$ asymmetries and $D^0-\bar D^0$ mixing}",
    eprint = "2401.06316",
    archivePrefix = "arXiv",
    primaryClass = "hep-ph",
    doi = "10.1103/PhysRevD.109.073008",
    journal = "Phys. Rev. D",
    volume = "109",
    number = "7",
    pages = "073008",
    year = "2024"
}

\end{document}